\documentclass{article}
\usepackage{spconf,amsmath,graphicx, xcolor, url,balance}
\usepackage{cite,amsfonts,amssymb,psfrag,amsthm,paralist}
\usepackage{graphicx}
\usepackage{epstopdf}
\usepackage{rotating}
\usepackage{dsfont}
\usepackage{color}
\usepackage{tikz}
\usetikzlibrary{plotmarks}
\usepackage{pgfplots}
\usetikzlibrary{calc}%,fillbetween
\usetikzlibrary{shapes,arrows,arrows.meta}
\usetikzlibrary{decorations.markings}
\usetikzlibrary{positioning}
\pgfplotsset{compat=1.10}
\usepackage{paralist}

\DeclareFontFamily{U}{mathx}{\hyphenchar\font45}
\DeclareFontShape{U}{mathx}{m}{n}{<-> mathx10}{}
\DeclareSymbolFont{mathx}{U}{mathx}{m}{n}
\DeclareMathAccent{\widebar}{0}{mathx}{"73}

\def\BibTeX{{\rm B\kern-.05em{\sc i\kern-.025em b}\kern-.08em T\kern-.1667em\lower.7ex\hbox{E}\kern-.125emX}}

\DeclareFontFamily{U}{mathx}{\hyphenchar\font45}
\DeclareFontShape{U}{mathx}{m}{n}{<-> mathx10}{}
\DeclareSymbolFont{mathx}{U}{mathx}{m}{n}

\makeatletter
\newtheorem*{rep@theorem}{\rep@title}
\newcommand{\newreptheorem}[2]{%
	\newenvironment{rep#1}[1]{%
		\def\rep@title{\Cref{##1}}%
		\begin{rep@theorem}}%
		{\end{rep@theorem}}}
\newcommand*{\textlabel}[2]{%
	\edef\@currentlabel{#1}% Set target label
	\phantomsection% Correct hyper reference link
	#1\label{#2}% Print and store label
}
\makeatother

\usepackage{scalerel}
\usepackage{stackengine}
\stackMath
\def\hatgap{2pt}
\def\subdown{-2pt}
\newcommand\reallywidehat[2][]{%
	\renewcommand\stackalignment{l}%
	\stackon[\hatgap]{#2}{%
		\stretchto{%
			\scalerel*[\widthof{$#2$}]{\kern-.6pt\bigwedge\kern-.6pt}%
			{\rule[-5\textheight]{0.1ex}{\textheight}}%WIDTH-LIMITED BIG WEDGE
		}{0.5ex}% THIS SQUEEZES THE WEDGE TO 0.5ex HEIGHT
		_{\smash{\belowbaseline[\subdown]{\scriptstyle#1}}}%
}}

\newtheorem{theorem}{Theorem}

\newtheorem{remark}{Remark}
\newtheorem{definition}{Definition}
\newtheorem{proposition}{Proposition}
\newtheorem{lemma}{Lemma}
\newtheorem{corollary}{Corollary}

\newcommand{\calX}{\mathcal{X}}
\newcommand{\calY}{\mathcal{Y}}
\newcommand{\calZ}{\mathcal{Z}}
\newcommand{\calP}{\mathcal{P}}
\newcommand{\calC}{\mathcal{C}}
\newcommand{\calT}{\mathcal{T}}
\newcommand{\bbE}{\mathbb{E}}
\newcommand{\bbP}{\mathbb{P}}
\newcommand{\TV}{\mathrm{TV}}

\DeclareMathOperator{\Var}{Var}
\DeclareMathOperator{\supp}{supp}

\title{SELECTED-SEQUENCE SIMULATION}

\name{Onur G{\"u}nl{\"u}$^{1,2}$ and Matthieu Bloch$^{3}$%
\thanks{The work of O. G{\"u}nl{\"u} was partially supported by the ZENITH Research and Leadership Career Development Fund, EU COST Action 6G-PHYSEC, the Swedish Foundation for Strategic Research (SSF) under Grant ID24-0087, and the German Federal Ministry of Research, Technology and Space (BMFTR) 6GEM+ Transfer Hub under Grants 16KIS2412 and 16KISS005.}
}

\address{$^{1}$Lehrstuhl f{\"u}r Nachrichtentechnik, Technische Universit{\"a}t Dortmund, Germany\\
$^{2}$Information Theory and Security Laboratory (ITSL), Link{\"o}ping University, Sweden\\
$^{3}$School of Electrical and Computer Engineering, Georgia Institute of Technology, U.S.A.\\
onur.guenlue@tu-dortmund.de, matthieu.bloch@ece.gatech.edu}

\begin{document}
	\topmargin=0mm
	%\ninept
	%
	\maketitle
	%%%%%%%%%%%%%%%%%%%%%%%%%%%%%%%%%%
		\begin{abstract}
		We study the selected-sample simulation problem, in which two terminals observe a fixed number of independent and identically distributed (i.i.d.) common samples with known distribution $p$, while one terminal transmits the index of a sample to the other to simulate a new distribution $q$, only known to the transmitting terminal. This setting is motivated by stochastic compression with side information, including federated learning scenarios, in which a client
        \begin{inparaenum}[1)]
        \item selects the index of a sample in a list of shared samples generated according to a server-side proposal distribution $p$; and
        \item communicates only the selected index to the server. 
        \end{inparaenum}
When distributions $p$ and $q$ have finite supports, $q$ is absolutely continuous w.r.t. $p$, and the common samples are i.i.d. sequences of length $n$, the logarithm of the required number of samples to approximate $q$ in total variation is on the order of $nD(q\|p)$, where $D(\cdot\|\cdot)$ is the Kullback-Leibler divergence. We also characterize the exact second-order term and establish a strong converse. We finally consider a noisy channel extension of the problem and establish a first-order result.
	\end{abstract}
	%%%%%%%%%%%%%%%%%%%%%%%%%%%%%%%%%%%%
	%%%%%%%%%%%%%%%%%%%%%%%%%%%%%%%%%%%%
	\section{Introduction}

Shared randomness enables index-based stochastic simulation, by which two terminals share a finite set of samples from which one terminal selects and sends an index while the other terminal outputs the indexed proposal sample. This abstraction is relevant to stochastic data compression with side information, randomized latent-representation transmission, and sample generation from noisy receiver-side observations. In the \emph{selected-sample simulation} model studied in this work, the \emph{proposal distribution} $p$ from which samples are drawn is known to both terminals, while the \emph{target distribution} $q$ is known at the encoding terminal. The encoder uses the realized proposal set of samples and the target distribution to select one of the shared samples, and the decoder reconstructs the selected sample from the communicated index. Since the reconstruction is itself random, performance is measured in terms of total variation between the induced decoder-output distribution and the target distribution.

A practical application motivating the finite-alphabet abstraction of selected-sample simulation is stochastic compression in federated learning. In such systems, a client may need to send a random model-update or posterior sample drawn from a client-specific distribution, while the server and the client can both generate common samples from a global distribution that is already available at the server~\cite{Isik2024}. Our model is relevant when the received sample itself, rather than only a fixed aggregate quantity such as an average update, will be reused as a distributionally faithful client-side sample, for example as a local posterior sample in Bayesian federated learning for uncertainty-aware prediction or subsequent randomized model updates. In this case, the client can use its target distribution $q$ to select one sample from the shared proposal codebook generated from $p$, and send only the selected index to the server.

The problem considered in this work is different from fixed-function importance sampling. Importance sampling estimates the expectation of a fixed function under a target distribution by reweighting samples from a proposal distribution. In contrast, selected-sample simulation requires the selected proposal sample itself to have a distribution close to the target distribution. Thus, even though the number of samples required in both settings~\cite{Chatterjee2018} is governed by the Kullback-Leibler (KL) divergence, fixed-function estimation guarantees do not by themselves imply total-variation simulation guarantees for the selected sample simulation problem.

Our noiseless selected-sample simulation results are closely related to the approximate rejection-sampling problem studied in~\cite{BlockPolyanskiy2023} and to a fixed-complexity selection sampler in the terminology of~\cite{FlamichWells2024}. These works provide general nonasymptotic and worst-case sample-complexity bounds, but neither states the exact fixed-error second-order expansion for a fixed product-distribution pair $(p^{\otimes n},q^{\otimes n})$ or the noisy threshold derived here. It is also related to minimal random coding and other sample-communication methods, in which shared candidate samples are generated from a reference distribution and the encoder communicates the index of a selected candidate \cite{HavasiMRC,TheisYosri2022,KairouzLDP,Isik2024,Khisti,LiMonograph}.
Our focus is the fixed-length, finite-alphabet product-distribution setting, for which we characterize the optimal number of proposal samples under total variation, including the fixed-error second-order term and a strong converse. The problem is also related to channel resolvability, channel synthesis, rate-distortion-perception, and randomized distributed function computation, which consider induced output distributions or rate regions under different operational constraints \cite{HanVerdu1993,OnurRDFCjournal,CuffChannelSynthesis,
WatanabeHayashi2014,Wagner2022rate,OursecureRDP}. In our model, the decoder output must be one of the proposal samples from a shared list.

Our main contribution is an exact fixed-error second-order characterization for the mismatched product-distribution setting in which the proposal codewords follow $p^{\otimes n}$ and the target distribution is $q^{\otimes n}$. The exact one-shot characterization underlying the analysis follows by specializing the covering-sampling duality of \cite[Theorem~3]{LiuYassaeeVerdu2019}, which permits arbitrary candidate marginals. Liu et al. also derive a fixed-error second-order result for memoryless joint-distribution simulation when the independent candidate codebooks have the desired marginals~\cite{LiuYassaeeVerdu2019}. In contrast, the mismatched setting here uses candidates drawn from $p^{\otimes n}$ to simulate the target $q^{\otimes n}$. For this mismatched product-distribution specialization, matching achievability and converse analyses yield the exact fixed-error second-order expansion about the first-order threshold $D(q\|p)$; we also record the corresponding strong converse. We also analyze a two-terminal noisy extension, in which the encoder observes a noiseless list of samples (also called ``codebook'') while the decoder observes the samples through a memoryless channel. The decoder outputs the channel output at the selected index, and the target distribution is imposed on the channel-output alphabet. We characterize the first-order threshold as the smallest $D(\rho\|p)$ over input distributions $\rho\ll p$ satisfying $\rho w=q$, with value $+\infty$ if no such distribution exists.

The remainder of the paper is organized as follows. Section~\ref{sec:notation} introduces notation, and Section~\ref{sec:models} defines the selected-sample simulation model. Section~\ref{sec:main} establishes the exact second-order result and the strong converse. Section~\ref{sec:noisymodel} defines the two-terminal noisy selected-sample model and proves its first-order threshold. Section~\ref{sec:conclusion} concludes the paper.

%%%%%%%%%%%%%%%%%%%%%%%%%%%%%%%%%%%%%%%%%%%%%%%%
\section{Notation}\label{sec:notation}
For a finite alphabet $\calX$, let $\calP(\calX)$ denote the set of probability mass functions on $\calX$ and $\supp(p)$ the support of $p\in\calP(\calX)$. For an integer $K\geq1$, write $[1:K]\triangleq\{1,\ldots,K\}$. Let $p^{\otimes n}$ denote the $n$-fold product distribution on $\calX^n$. Expectations, probabilities, and variances are denoted by $\bbE[\cdot]$, $\bbP[\cdot]$, and $\Var(\cdot)$, respectively, and subscripts, e.g., $\bbE_{Y\sim q}[\cdot]$, specify the distribution. All logarithms are natural. For distributions $p,q\in\calP(\calX)$ with $q\ll p$, define the information density
\begin{align}
    \imath_{q\|p}(x)\triangleq\log\frac{q(x)}{p(x)}
\end{align}
for all $x$ such that $q(x)>0$, and set $\imath_{q\|p}(x)=-\infty$ when $q(x)=0$. For product distributions $q^{\otimes n}$ and $p^{\otimes n}$, the block information density takes the form
\begin{align}
    \imath_n(y^n)\triangleq\log\frac{q^{\otimes n}(y^n)}{p^{\otimes n}(y^n)}=    \sum_{i=1}^{n}\imath_{q\|p}(y_i).
    \label{eq:block_info_density}
\end{align}
The KL divergence is
\begin{align}
    D(q\|p)\triangleq \bbE_{Y\sim q}\big[\imath_{q\|p}(Y)\big].
\end{align}
For $\gamma\in\mathbb{R}$, define the information-density truncation set
\begin{align}
    \calT_\gamma(p,q)\triangleq\{x\in\calX:\imath_{q\|p}(x)\leq\gamma\}.
\end{align}
When $p$ and $q$ are clear from context, we write $\calT_\gamma$. For probability distributions $p$ and $q$ on the same finite alphabet, the total variation distance is 
\begin{align}
    d_{\TV}(p,q)\!\triangleq \!\sup_A |p(A)\!-\!q(A)|\!=\!\frac12\sum_\omega |p(\omega)\!-\!q(\omega)|.
\end{align}
$\Phi(\cdot)$ is the standard Gaussian cumulative distribution function. We write $U_n\xrightarrow{\mathsf d} U$ for convergence in distribution, and $U_n\xrightarrow{\mathsf P} c$ for convergence in probability to a constant $c$, i.e., for every $\epsilon>0$, we have
\begin{align}
    \lim_{n\to\infty}\mathbb P[|U_n-c|>\epsilon]=0 .
\end{align}

%%%%%%%%%%%%%%%%%%%%%%%%%%%%%%%
%%%%%%%%%%%%%%%%%%%%%%%%%%%%%%%
\section{System Model}\label{sec:models}
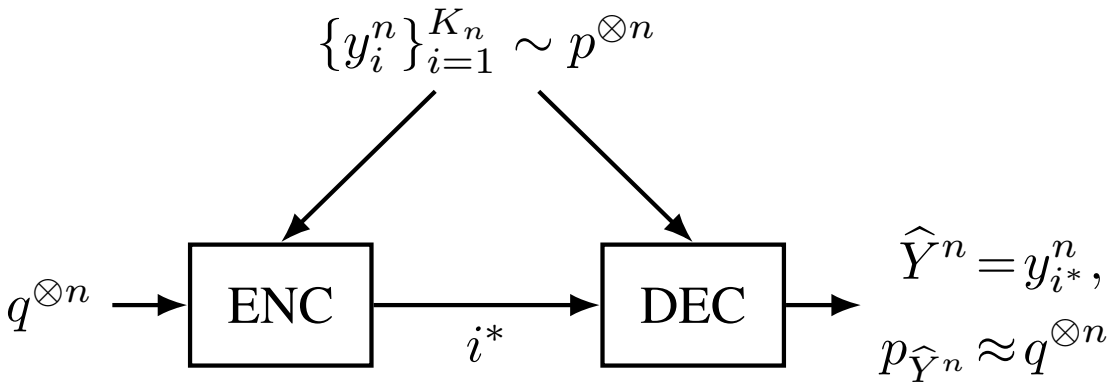
\begin{figure}[t]
  \centering
  \begin{tikzpicture}[
    block/.style={draw, rectangle, minimum width=1.2cm, minimum height=0.8cm, thick, font=\normalsize},
    arrow/.style={-{Latex[length=2mm]}, thick},
    node distance=1.5cm
    ]
    % Encoder block
    \node[block] (enc) {ENC};
    % Decoder block
    \node[block, right=1.5cm of enc] (dec) {DEC};
    % Equation node on top, centered between enc and dec
    \node[above=1.0cm of $(enc.north)!0.5!(dec.north)$] (eq) 
    {$\{y^n_i\}_{i=1}^{K_n} \sim p^{\otimes n}$};
    % Arrows from equation down to ENC and DEC
    \draw[arrow] (eq) -- (enc.north);
    \draw[arrow] (eq) -- (dec.north);
    % Input g into ENC (from below)
    \node[left=0.5cm of enc] (input) {$q^{\otimes n}$};
    \draw[arrow] (input) -- (enc);
    % Arrow from ENC to DEC labeled M
    \draw[arrow] (enc) -- node[midway, below] {$i^*$} (dec);
    % Output from DEC
    %\node[right=0.5cm of dec] (output) {$\widehat Y^n=y_{i^*}^n, P_{\widehat Y^n}\approx q^{\otimes n}$};
    \node[right=0.5cm of dec] (output) 
{$
\begin{aligned}
\widehat{Y}^n &\!=\! y_{i^*}^n,\\
p_{\widehat{Y}^n} &\!\approx\! q^{\otimes n}
\end{aligned}
$};
    \draw[arrow] (dec) -- (output);
  \end{tikzpicture}
  \caption{Selected sample simulation problem.}
  \label{fig:model}
\end{figure}

Consider the model illustrated in Fig.~\ref{fig:model}. Let $\calY$ be a finite alphabet and let $p,q\in\calP(\calY)$. The terminals observe the same random codebook $\{Y_i^n\}_{i=1}^{K_n}$, where $Y_1^n,\ldots,Y_{K_n}^n$ are i.i.d. according to $p^{\otimes n}$, which is known to both terminals. The encoder also knows $q$ and selects $I^*\in[1:K_n]$ for transmission according to a stochastic kernel $p_{I^*|Y_1^n,\ldots,Y_{K_n}^n}$. Upon receiving $I^*$, the decoder outputs $Y_{I^*}^n$, whose distribution should approximate $q^{\otimes n}$. We call this model \emph{selected sample simulation}. The performance of a selected sample simulation scheme is measured in terms of the codebook rate $R\triangleq \frac{\log K_n}{n}$ and in terms of the total variation distance $d_{\TV}\!\left(p_{\widehat Y^n},q^{\otimes n}\right)$, where $\widehat Y^n \triangleq Y_{I^*}^n$ and $p_{\widehat Y^n}$ denotes the distribution induced by the random common samples $\{Y_i^n\}_{i=1}^{K_n}$ and by the stochastic encoder.

\begin{definition}\label{def:selected_ach}
For $\delta>0$, let $M^*(n,\delta)$ denote the minimum of $\log K_n$ over all selected sample simulation schemes such that
\begin{align}
    d_{\TV}\!\left(p_{\widehat Y^n},q^{\otimes n}\right)\leq \delta .
\end{align}
A rate $R$ is selected-sample achievable for the proposal-target pair $(p,q)$ if there exist encoder/decoder pairs operating on sequences of increasing block length $n$ such that
\begin{align}
  \limsup_{n\to\infty}\frac{\log K_n}{n}\leq R,
  \qquad
  \lim_{n\to\infty}
  d_{\TV}\!\left(p_{\widehat Y^n},q^{\otimes n}\right)=0.
\end{align}
The asymptotically smallest achievable rate is called the selected sample capacity. 
\end{definition}

Beyond the fixed-budget selection works mentioned above and the federated-learning motivation~\cite{Isik2024}, related comparisons include causal and noncausal variable-length samplers~\cite{Liu_2018}. The present model differs in that the budget $K_n$ is fixed and one length-$n$ proposal sequence is selected. The formulation is also related to constrained random-number  generation~\cite{InformationSpectrumMethods, Vembu1995} and channel synthesis~\cite{CuffChannelSynthesis}, but our model differs again in that the target distribution $q$ is unavailable at the decoder and its output is constrained to be one of the realized proposal sequences.

%%%%%%%%%%%%%%%%%%%%%%%%%%%%%%%%%%%%%%%%%%%%%%
\section{Main Results}\label{sec:main}

Our main result is the following theorem.
\begin{theorem}\label{thm:main_result}
  Suppose that $q\ll p$ and
  \begin{align}
    0<V\triangleq \Var_{Y\sim q}\left[\log\frac{q(Y)}{p(Y)}\right]<\infty .
  \end{align}
  Then, for every $\delta\in(0,1)$, as $n\to\infty$, we have
  \begin{multline}
    M^*(n,\delta)= nD(q\|p)+\sqrt{nV}\,\Phi^{-1}(1-\delta)+o(\sqrt n).
  \end{multline}
  In particular, the selected-sample simulation capacity is $D(q\|p)$. Moreover, a strong converse holds in the sense that for any sequence of selected-sample schemes satisfying $\limsup_{n\to\infty}\frac{\log K_n}{n}<D(q\|p)$, we have
  \begin{align}
    \lim_{n\to\infty} d_{\TV}\!\left(p_{\widehat Y^n},q^{\otimes n}\right)=1,
  \end{align}
  where $\widehat Y^n=Y_{I^*}^n$.
\end{theorem}

\begin{proof}
The achievability proof follows from Proposition~\ref{thm:ss_ach}, given below. For the converse proof, apply Theorem~\ref{thm:second_order}, given below, with $\varepsilon=\delta$ to a sequence of schemes attaining $M^*(n,\delta)$ up to an $o(\sqrt n)$ additive term. Since such schemes satisfy $d_{\TV}(p_{\widehat Y^n},q^{\otimes n})\leq \delta$ for every $n$, the limsup condition in Theorem~\ref{thm:second_order} holds. This gives the matching lower bound. Moreover, the first-order strong converse follows from Theorem~\ref{thm:first_order_converse}, given below.
\end{proof}

The threshold $D(q\|p)$ reflects the constraint that the decoder output must be one of the realized proposal sequences. Its appearance is consistent with KL-based sample-size scaling in importance sampling~\cite{Chatterjee2018}; for the product-distribution setting considered here, the first-order result corresponds to $K_n=\exp(nD(q\|p)+o(n))$, while the second-order result identifies the exact fixed-error $\sqrt n$ refinement.

%%%%%%%%%%
\subsection{Achievability proof}
\label{sec:achievability-proof}

This subsection proves the achievability part of the selected-sample second-order result by using the covering-sampling duality of \cite[Theorem~3]{LiuYassaeeVerdu2019}.

\begin{proposition}\label{thm:ss_ach}
  Suppose that $q\ll p$ and
  \begin{align}
    0<V\triangleq \Var_{Y\sim q}\left[\log\frac{q(Y)}{p(Y)}\right]<\infty.
  \end{align}
  Then, for every $\delta\in(0,1)$, as $n\to\infty$, we have
  \begin{align}
    M^*(n,\delta)\leq nD(q\|p)+\sqrt{nV}\,\Phi^{-1}(1-\delta) +o(\sqrt n)
  \end{align}
  and the upper bound can be achieved.
\end{proposition}

\begin{proof}
Let $q_n \triangleq q^{\otimes n}$ and $p_n \triangleq p^{\otimes n}$. By specializing the covering-sampling duality of \cite[Theorem~3]{LiuYassaeeVerdu2019} to one codebook, i.e., by taking one of the two alphabets there to be a singleton, we obtain
\begin{align}
    &\inf_{p_{I^*|Y_1^n,\ldots,Y_{K_n}^n}} d_{\TV}(p_{\widehat Y^n},q_n) \nonumber\\
    &\qquad\quad =\sup_{A\subseteq\calY^n}\left\{q_n(A)-\left[1-\left(1-p_n(A)\right)^{K_n}\right]\right\},\label{eq:covering_sampling_duality_selected}
\end{align}
where $Y_1^n,\ldots,Y_{K_n}^n$ are i.i.d. according to $p_n$ and
$\widehat Y^n=Y_{I^*}^n$.

Fix $\gamma_n>0$ and define
\begin{align}
    B_n\triangleq\left\{y^n\in\calY^n:\imath_n(y^n)\leq \log K_n-\gamma_n\right\}.
\end{align}
For an arbitrary set $A\subseteq\calY^n$, write $r_n(A)\triangleq q_n(A\cap B_n)$. For every $y^n\in B_n$, we have
\begin{align}
    \log\frac{q_n(y^n)}{p_n(y^n)}\leq \log K_n-\gamma_n,
\end{align}
and hence
\begin{align}
    p_n(A\cap B_n)\geq\frac{e^{\gamma_n}}{K_n}q_n(A\cap B_n)=\frac{e^{\gamma_n}}{K_n}r_n(A).
    \label{eq:pn_lower_bound_good_set}
\end{align}
Therefore, we obtain
\begin{align}
    1-\left(1-p_n(A)\right)^{K_n}&\geq 1-\left(1-p_n(A\cap B_n)\right)^{K_n}\nonumber\\
    &\geq1-\left(1-\frac{e^{\gamma_n}}{K_n}r_n(A)\right)^{K_n}.
    \label{eq:coverage_lower_bound}
\end{align}
Using the elementary inequality
\begin{align}
    \left(1-\frac{\alpha r}{K}\right)^K\leq 1-r+e^{-\alpha},\qquad\alpha>0,\quad 0\le r\le1,
    \label{eq:covering_elementary_ineq}
\end{align}
with $\alpha=e^{\gamma_n}$, $r=r_n(A)$, and $K=K_n$, gives
\begin{align}
    1-\left(1-\frac{e^{\gamma_n}}{K_n}r_n(A)\right)^{K_n}\geq r_n(A)-e^{-e^{\gamma_n}}.
    \label{eq:coverage_good_mass}
\end{align}
This elementary inequality is the same covering inequality used in \cite[Eq.~(6)]{LiuYassaeeVerdu2019}. Combining
\eqref{eq:coverage_lower_bound} and \eqref{eq:coverage_good_mass}, we obtain
\begin{align}
    q_n(A)\!-\!\left[1-\left(1\!-\!p_n(A)\right)^{K_n}\right]&\!\leq\!q_n(A)-r_n(A)+e^{-e^{\gamma_n}}\nonumber\\
    &\leq q_n(B_n^c)+e^{-e^{\gamma_n}}\label{eq:ach_bound_any_A}
\end{align}
where $B_n^c$ is the complement of $B_n$. Since this holds for every $A\subseteq\calY^n$, \eqref{eq:covering_sampling_duality_selected} yields the existence of a selected-sample scheme satisfying
\begin{align}
    &d_{\TV}(p_{\widehat Y^n},q_n)\nonumber\\
    &\leq\bbP_{Y^n\sim q^{\otimes n}}\left[\imath_n(Y^n)> \log K_n-\gamma_n\right]+e^{-e^{\gamma_n}}.
    \label{eq:second_order_ach_bound}
\end{align}

Moreover, let $a_\delta\triangleq \Phi^{-1}(1-\delta)$. Fix an arbitrary $\eta>0$ and choose
\begin{align}
    K_n=\left\lceil\exp\left(nD(q\|p)+\sqrt{nV}\,(a_\delta+\eta)\right)\right\rceil .
    \label{eq:Kn_second_order_ach}
\end{align}
Choose $\gamma_n\to\infty$ with $\gamma_n=o(\sqrt n)$. Then, we have
\begin{align}
    b_n\triangleq\frac{\log K_n-\gamma_n-nD(q\|p)}{\sqrt{nV}} = a_\delta+\eta+o(1).
    \label{eq:threshold_second_order_ach}
\end{align}
Under $Y^n\sim q^{\otimes n}$, we obtain $\imath_n(Y^n)=\sum_{i=1}^{n}\log\frac{q(Y_i)}{p(Y_i)}$. Since $0<V<\infty$, the central limit theorem gives
\begin{align}
    G_n\triangleq\frac{\imath_n(Y^n)-nD(q\|p)}{\sqrt{nV}}\xrightarrow{\mathsf d} \mathcal N(0,1).
\end{align}
Since the Gaussian distribution is continuous, convergence in distribution with $b_n\to a_\delta+\eta$ implies
\begin{align}
\mathbb P[G_n>b_n]\to 1-\Phi(a_\delta+\eta).
\end{align}
Together with \(e^{-e^{\gamma_n}}\to0\), \eqref{eq:second_order_ach_bound}
therefore yields
\begin{align}
    \limsup_{n\to\infty}d_{\TV}(p_{\widehat Y^n},q_n) \leq 1-\Phi(a_\delta+\eta).
\end{align}
Since $\eta>0$ and $\Phi(\cdot)$ is strictly increasing, we have $1-\Phi(a_\delta+\eta)<1-\Phi(a_\delta)=\delta$. Thus, for all sufficiently large $n$, the scheme satisfies
\begin{align}
    d_{\TV}(p_{\widehat Y^n},q_n)\leq \delta.\label{eq:achievabilityintermediate}
\end{align}
Consequently, for every fixed $\eta>0$ and all sufficiently large $n$, there exists a selected-sample scheme satisfying \eqref{eq:achievabilityintermediate} and
\begin{align}
    M^*(n,\delta)  \leq    nD(q\|p)+\sqrt{nV}(a_\delta+\eta)+o(1).
\end{align}
Equivalently, we have
\begin{align}
    \limsup_{n\to\infty} \frac{M^*(n,\delta)-nD(q\|p)}{\sqrt{nV}}
    \leq a_\delta+\eta.\label{eq:Mstarupperbound}
\end{align}
Since the preceding bound on \(M^*(n,\delta)\) holds for every fixed
$\eta>0$, and the left-hand side of \eqref{eq:Mstarupperbound} does not depend on $\eta$, letting $\eta\downarrow0$ gives
\begin{align}
   \limsup_{n\to\infty}\frac{M^*(n,\delta)-nD(q\|p)}{\sqrt{nV}}\leq a_\delta,
\end{align}
which is equivalent to
\begin{align}
    M^*(n,\delta) \leq   nD(q\|p)+\sqrt{nV}\Phi^{-1}(1-\delta)+o(\sqrt n)
\end{align}
which proves the proposition.
\end{proof}

%%%%%%%%%%%%%%%%%
\subsection{Selected-Sample Converse}
The following support/coverage bound follows from the converse direction of the one-codebook specialization of \cite[Theorem~3]{LiuYassaeeVerdu2019}. We include a direct proof for completeness. It uses only the fact that the decoder output must belong to the realized proposal codebook and is operationally different from the fixed-function importance-sampling converse in \cite{Chatterjee2018} and channel-resolvability converses such as in \cite{HanVerdu1993,WatanabeHayashi2014}.

\begin{lemma}\label{lem:nonasymp_converse}
For every selected-sample scheme and every set $\mathcal{A}\subseteq\calY^n$, we have
\begin{align}
    &d_{\TV}(p_{\widehat Y^n},q^{\otimes n})\nonumber\\
    &\geq  \bbP_{Y^n\sim q^{\otimes n}}[Y^n\in \mathcal{A}]  -\left[1-\left(1-p^{\otimes n}(\mathcal{A})\right)^{K_n}\right].  \label{eq:nonasymp_converse}
\end{align}
\end{lemma}

\begin{proof}
Since $\widehat Y^n$ is one of the codebook sequences, we have
\begin{align}
    \{\widehat Y^n\in \mathcal{A}\}    \subseteq   \{\exists j\in[1:K_n]:Y_j^n\in \mathcal{A}\}.
\end{align}
Thus, we have
\begin{align}
    \bbP[\widehat{Y}^n\in \mathcal{A}]\leq  1-\left(1-p^{\otimes n}(\mathcal{A})\right)^{K_n}\label{eq:boundonyhatnbeinginA}
\end{align}
because the proposal samples are i.i.d. We also have
\begin{align}
    d_{\TV}(p_{\widehat Y^n},q^{\otimes n}) \!\geq\! \bbP_{Y^n\!\sim\! q^{\otimes n}}[Y^n\in \mathcal{A}]\!-\!\bbP[\widehat{Y}^n\!\in\! \mathcal{A}]
\end{align}
which proves \eqref{eq:nonasymp_converse} when combined with \eqref{eq:boundonyhatnbeinginA}.
\end{proof}

Choosing the test set as a high-information-density set gives the following likelihood-ratio converse.

\begin{corollary}\label{cor:lr_converse}
For $t\in\mathbb{R}$, let $\mathcal{A}_t\triangleq \{y^n:\imath_n(y^n)\geq t\}$. Then, we have
\begin{align}
    &d_{\TV}(p_{\widehat Y^n},q^{\otimes n})\nonumber\\
    &\geq    \bbP_{Y^n\sim q^{\otimes n}}[Y^n\in \mathcal{A}_t]\nonumber\\
    &\qquad  -\left[1-\left(1-\min\{1,e^{-t}\bbP_{Y^n\sim q^{\otimes n}}[Y^n\in \mathcal{A}_t]\}\right)^{K_n}\right].
    \label{eq:lr_converse}
\end{align}
In particular, we also obtain the weaker bound
\begin{align}
    d_{\TV}(p_{\widehat Y^n},q^{\otimes n})
    \geq
    \bbP_{Y^n\sim q^{\otimes n}}[Y^n\in \mathcal{A}_t]-K_ne^{-t}.
    \label{eq:lr_union}
\end{align}
\end{corollary}

\begin{proof}
Apply Lemma~\ref{lem:nonasymp_converse} with $\mathcal{A}=\mathcal{A}_t$. On $\mathcal{A}_t$, we have $p^{\otimes n}(y^n)\leq e^{-t}q^{\otimes n}(y^n)$ and therefore
\begin{align}
    &p^{\otimes n}(\mathcal{A}_t) = \sum_{y^n\in \mathcal{A}_t}p^{\otimes n}(y^n)\nonumber\\
    &\leq e^{-t}  \sum_{y^n\in \mathcal{A}_t}q^{\otimes n}(y^n)= e^{-t}\bbP_{Y^n\sim q^{\otimes n}}[Y^n\in \mathcal{A}_t].
\end{align}
Since also $p^{\otimes n}(\mathcal{A}_t)\leq 1$, we have
\begin{align}
    p^{\otimes n}(\mathcal{A}_t)\leq \min\{1,e^{-t}\bbP_{Y^n\sim q^{\otimes n}}[Y^n\in \mathcal{A}_t]\}.\label{eq:ppowernAtbound}
\end{align}
As the function $x\mapsto 1-(1-x)^K$ is increasing on $[0,1]$, combining
\eqref{eq:nonasymp_converse} and \eqref{eq:ppowernAtbound} proves \eqref{eq:lr_converse}. The weaker bound \eqref{eq:lr_union} follows from Bernoulli's inequality $1-(1-x)^K\leq Kx$ and $\bbP_{Y^n\sim q^{\otimes n}}[Y^n\in \mathcal{A}_t]\leq1$. The weaker bound \eqref{eq:lr_union} is also implied by the general selector likelihood-ratio bound given in~\cite{BlockPolyanskiy2023}.
\end{proof}

The likelihood-ratio converse gives the following first-order strong converse result.

\begin{theorem}\label{thm:first_order_converse}
Suppose \(q\ll p\). If a sequence of selected-sample schemes satisfies
\begin{align}
    \limsup_{n\to\infty}\frac{\log K_n}{n}\leq R<D(q\|p),
\end{align}
then we have $d_{\TV}(p_{\widehat Y^n},q^{\otimes n})\to 1$.
\end{theorem}    

\begin{proof}
Let $\gamma_n\to\infty$ with $\gamma_n=o(n)$ and set $t_n \triangleq \log K_n+\gamma_n$. Applying Corollary~\ref{cor:lr_converse} with $t= t_n$, we have
\begin{align}
    &d_{\TV}(p_{\widehat Y^n},q^{\otimes n})\nonumber\\
    &\geq \bbP_{Y^n\sim q^{\otimes n}}\left[\imath_n(Y^n)\geq \log K_n+\gamma_n\right]    -e^{-\gamma_n}.
\end{align}
We next show that the probability term tends to $1$. Under
$Y^n\sim q^{\otimes n}$, the coordinates $Y_1,\ldots,Y_n$ are i.i.d.
according to $q$. Hence, the single-letter information densities $\imath_{q\|p}(Y_i)$ for $i=1,\ldots,n$ are i.i.d. random variables with
$\bbE[\imath_{q\|p}(Y_i)]=D(q\|p)$. Moreover, by \eqref{eq:block_info_density}, we have
$\frac{1}{n}\imath_n(Y^n)=\frac{1}{n}\sum_{i=1}^{n} \imath_{q\|p}(Y_i)$. Since $\calY$ is finite and $q\ll p$, the random variables $\imath_{q\|p}(Y_i)$ have
finite expectation. Therefore, by the weak law of large numbers, we have $\frac{1}{n}\imath_n(Y^n)\xrightarrow{\mathsf P} D(q\|p)$. Since $\gamma_n=o(n)$ and $\limsup_{n\to\infty}\frac{\log K_n}{n}\leq R$, we have
\begin{align}
    \limsup_{n\to\infty}\frac{\log K_n+\gamma_n}{n}\leq R .
\end{align} 
Because $R<D(q\|p)$, there exists a constant $\eta>0$ such that, for all
sufficiently large $n$, we have $\frac{\log K_n+\gamma_n}{n}\leq D(q\|p)-\eta$. Consequently, we obtain
\begin{align}
    &\bbP_{Y^n\sim q^{\otimes n}}\left[
    \imath_n(Y^n)\geq \log K_n+\gamma_n\right] \nonumber\\
    &=    \bbP_{Y^n\sim q^{\otimes n}}\left[\frac{1}{n}\imath_n(Y^n)\geq  \frac{\log K_n+\gamma_n}{n}\right] \nonumber\\
    &\geq   \bbP_{Y^n\sim q^{\otimes n}}\left[\frac{1}{n}\imath_n(Y^n)\geq D(q\|p)-\eta\right],
\end{align}
and the last probability tends to $1$ by the weak law of large numbers.
Moreover, $e^{-\gamma_n}\to0$ because $\gamma_n\to\infty$. Hence, we have $\liminf_{n\to\infty} d_{\TV}(p_{\widehat Y^n},q^{\otimes n})\geq 1$, resulting in $d_{\TV}(p_{\widehat Y^n},q^{\otimes n})\to 1$, proving the strong converse.
\end{proof}

The same likelihood-ratio converse yields the following second-order necessary condition at fixed total-variation.

\begin{theorem}\label{thm:second_order} 
Suppose that $q\ll p$ and
\begin{align}
    0<V\triangleq \Var_q\!\left[\log\frac{q(Y)}{p(Y)}\right]<\infty .
\end{align}
If a sequence of selected-sample schemes satisfies
\begin{align}
    \limsup_{n\to\infty}d_{\TV}(p_{\widehat Y^n},q^{\otimes n})\leq\varepsilon,
    \qquad 0<\varepsilon<1,\label{eq:Secondoderlimsupcond}
\end{align}
then we have
\begin{align}
    \log K_n\!\geq\! nD(q\|p)+\sqrt{nV}\,\Phi^{-1}(1\!-\!\varepsilon)\!+\!o(\sqrt n)
    \label{eq:second_order_converse}.
\end{align}
\end{theorem}

\begin{proof}
Let $a_\varepsilon \triangleq \Phi^{-1}(1-\varepsilon)$. Suppose that there exist $\eta>0$ and a subsequence, denoted by $n$, such that
\begin{align}
    \log K_n  \leq nD(q\|p)+\sqrt{nV}\,(a_\varepsilon-\eta). \label{eq:second_order_contradiction}
\end{align}
Choose $\gamma_n\to\infty$ with $\gamma_n=o(\sqrt n)$ and use Corollary~\ref{cor:lr_converse} with $t= t_n=\log K_n+\gamma_n$. Since
$\gamma_n=o(\sqrt n)$ and $V>0$, for all sufficiently large $n$ on this
subsequence, we have $\frac{\gamma_n}{\sqrt{nV}}\leq \frac{\eta}{2}$. Thus, together with \eqref{eq:second_order_contradiction}, we have
\begin{align}
    \log K_n+\gamma_n
    \leq nD(q\|p)+\sqrt{nV}\left(a_\varepsilon-\frac{\eta}{2}\right).
\end{align}
Hence, we have
\begin{align}
    &\left\{\frac{\imath_n(Y^n)-nD(q\|p)}{\sqrt{nV}}
        \geq a_\varepsilon-\frac{\eta}{2}\right\} \nonumber\\
    &\subseteq   \left\{\imath_n(Y^n)\geq \log K_n+\gamma_n\right\}.
\end{align}
Therefore, Corollary~\ref{cor:lr_converse} yields, for all sufficiently large
$n$ on this subsequence,
\begin{align*}
    &d_{\TV}(p_{\widehat Y^n},q^{\otimes n})\nonumber\\
    &\geq\! \bbP_{Y^n\sim q^{\otimes n}}\left[
        \frac{\imath_n(Y^n)-nD(q\|p)}{\sqrt{nV}}
        \geq   a_\varepsilon-\frac{\eta}{2}\right] -e^{-\gamma_n}.
\end{align*}
By the central limit theorem, we obtain
\begin{align}
    \frac{\imath_n(Y^n)-nD(q\|p)}{\sqrt{nV}}\xrightarrow{\mathsf d} \mathcal N(0,1),
\end{align}
and hence the probability term tends to
$1-\Phi\left(a_\varepsilon-\frac{\eta}{2}\right)$. Since
$a_\varepsilon=\Phi^{-1}(1-\varepsilon)$ and $\Phi$ is strictly increasing, we have
$1-\Phi\left(a_\varepsilon-\frac{\eta}{2}\right)>1-\Phi(a_\varepsilon)= \varepsilon$, which contradicts \eqref{eq:Secondoderlimsupcond}. Thus, \eqref{eq:second_order_converse} follows.
\end{proof}

\begin{remark}
A converse at scale $D(q\|p)$ cannot hold for every fixed test function. For example, if $f\equiv0$, both the target expectation and its importance-sampling estimate are identically zero for every $K$, while $D(q\|p)$ can be arbitrarily large. The converse in \cite[Theorem~1.1]{Chatterjee2018} instead considers the constant function $f\equiv1$. Thus, a fixed-function importance-sampling converse does not imply a selected-sample total-variation converse.
\end{remark}

%%%%%%%%%%%%%%%%%%%%%%%%%%%%%%%%%%%%%%%%
\section{Two-terminal noisy model} \label{sec:noisymodel}
We next define a noisy extension of the main system model depicted in Fig. \ref{fig:model}. Let $\calX$ and $\calZ$ be finite alphabets, and $w:\calX\to\calP(\calZ)$ be a memoryless channel. For $x^n\in\calX^n$ and $z^n\in\calZ^n$, write $w^{\otimes n}(z^n|x^n)\triangleq\prod_{i=1}^{n} w(z_i|x_i)$. For each blocklength $n$, the encoder observes a noiseless proposal codebook $\calC_X \triangleq (X_1^n,\ldots,X_{K_n}^n)$, where $X_1^n,\ldots,X_{K_n}^n$ are \text{i.i.d.} according to $p^{\otimes n}$. Conditionally on $\calC_X$, the decoder observes the noisy codebook
\begin{align}
    \calC_Z \triangleq (Z_1^n,\ldots,Z_{K_n}^n),   \qquad  Z_j^n|X_j^n\sim w^{\otimes n}(\cdot|X_j^n),
\end{align}
independently across $j\in[1:K_n]$. The encoder selects an index $J\in[1:K_n]$ using only $\calC_X$ and private randomness independent of the channel outputs. The decoder receives $J$ and outputs $\widehat Z^n \triangleq Z_J^n$. The target distribution is $q^{\otimes n}$ on $\calZ^n$, and performance is measured by $d_{\TV}(p_{\widehat Z^n},q^{\otimes n})$.

We next identify the first-order threshold for this two-terminal noisy model.

\begin{theorem}\label{thm:noisy_converse}
Consider the noisy selected-sample model with $K_n=\lceil e^{nR}\rceil$. Define
\begin{align}
    R_W(q|p)   \triangleq \inf_{\substack{\rho\in\calP(\calX):\, \rho\ll p,\\ \rho w=q}} D(\rho\|p) \label{eq:noisy_threshold}
\end{align}
where we define $(\rho w)(z)=\sum_x \rho(x)w(z|x)$, and where the infimum is $+\infty$ if the feasible set is empty.

If $R>R_W(q|p)$, there exists a sequence of two-terminal noisy selected-sample schemes with $d_{\TV}(p_{\widehat Z^n},q^{\otimes n})\!\to\!0$.

If $0\le R<R_W(q|p)$, every sequence of two-terminal noisy
selected-sample schemes satisfies $d_{\TV}(p_{\widehat Z^n},q^{\otimes n})\to 1$.
\end{theorem}

\begin{proof}
We first prove achievability. Let $R>R_W(q|p)$ and choose
$\rho\in\calP(\calX)$ such that $\rho\ll p$, $\rho w=q$, and
$D(\rho\|p)<R$. Applying the selected-sample achievability bound
obtained from the covering-sampling duality of
\cite[Theorem~3]{LiuYassaeeVerdu2019} with proposal distribution
$p^{\otimes n}$ and target distribution $\rho^{\otimes n}$, there exists an
index-selection rule based on $\calC_X$ such that, for every
$\gamma_n\to\infty$ with $\gamma_n=o(n)$, we have
\begin{align}
    &d_{\TV}(p_{\widehat X^n},\rho^{\otimes n})\nonumber\\
    &\leq \bbP_{\widetilde X^n\sim \rho^{\otimes n}} \left[\log\frac{\rho^{\otimes n}(\widetilde X^n)}{p^{\otimes n}(\widetilde X^n)}>\log K_n-\gamma_n \right]+e^{-e^{\gamma_n}},
    \label{eq:noisy_input_ach_bound}
\end{align}
where $\widehat X^n\triangleq X_J^n$. Under
$\widetilde X^n\sim\rho^{\otimes n}$, we have
\begin{align}
    \frac{1}{n}\log\frac{\rho^{\otimes n}(\widetilde X^n)}{p^{\otimes n}(\widetilde X^n)}=\frac{1}{n}\sum_{i=1}^{n}\log\frac{\rho(\widetilde X_i)}{p(\widetilde X_i)}\xrightarrow{\mathsf P} D(\rho\|p).
\end{align}
by the weak law of large numbers. Since $K_n=\lceil e^{nR}\rceil$,
$\gamma_n=o(n)$, and $R>D(\rho\|p)$, the probability term in
\eqref{eq:noisy_input_ach_bound} tends to zero. Hence, we have $d_{\TV}(p_{\widehat X^n},\rho^{\otimes n})\to0$.
Since $J$ is selected using only $\calC_X$ and private randomness independent of the channel outputs, the selected noisy output satisfies $p_{\widehat Z^n}=p_{\widehat X^n}w^{\otimes n}$. Moreover, $\rho^{\otimes n}w^{\otimes n}=q^{\otimes n}$ since $\rho w=q$ and the channel is memoryless. By the contraction of total variation under a common stochastic kernel, we have
\begin{align}
    d_{\TV}(p_{\widehat Z^n},q^{\otimes n})&= d_{\TV}(p_{\widehat X^n}w^{\otimes n}, \rho^{\otimes n}w^{\otimes n}) \nonumber\\
    &\leq  d_{\TV}(p_{\widehat X^n},\rho^{\otimes n})\to0 
\end{align}
which proves the achievability.

We next prove the strong converse. Assume $0\le R<R_W(q|p)$. For $z^n\in\calZ^n$, let $T_{z^n}$ denote its empirical type. For $\eta>0$, define the receiver-side typical set
\begin{align}
    \mathcal{A}_{n,\eta} \triangleq \{z^n\in\mathcal Z^n:d_{\TV}(T_{z^n},q)\le \eta\}.
\end{align}
By the weak law of large numbers, we have
\begin{align}
    q^{\otimes n}(\mathcal{A}_{n,\eta})\to1.
    \label{eq:q_typical_noisy}
\end{align}
For $x^n\in\calX^n$, define $(T_{x^n}w)(z)\triangleq \sum_{x\in\calX}T_{x^n}(x)w(z|x)$ and the encoder-side set
\begin{align}
    B_{n,\eta} \triangleq \{x^n\in\mathcal X^n:d_{\TV}(T_{x^n}w,q)\le 2\eta\}.
\end{align}
If $x^n\notin B_{n,\eta}$ and $z^n\in \mathcal{A}_{n,\eta}$, then by the triangle inequality we have $d_{\TV}(T_{z^n},T_{x^n}w)>\eta$. Therefore, by a union bound over $\calZ$ and Hoeffding's inequality \cite{hoeffding1963probability}, uniformly over all $x^n\notin B_{n,\eta}$, we obtain
\begin{align}
    w^{\otimes n}(\mathcal{A}_{n,\eta}|x^n)\le 2|\mathcal Z|\exp\left(
-\frac{8n\eta^2}{|\mathcal Z|^2}\right).
    \label{eq:hoeffding_noisy}
\end{align}
Since the encoder chooses $J$ using only $\calC_X$ and private randomness independent of the channel outputs, we have
\begin{align}
    &\bbP[\widehat Z^n\in \mathcal{A}_{n,\eta}]
    =
    \bbE\!\left[
    w^{\otimes n}(\mathcal{A}_{n,\eta}|\widehat X^n)
    \right] \nonumber\\
    &\le
    \bbP[\widehat X^n\in B_{n,\eta}]
    +2|\calZ|\exp\!\left(-\frac{8n\eta^2}{|\calZ|^2}\right).
    \label{eq:noisy_A_bound_start}
\end{align}
Because $\widehat X^n$ is one of the proposal sequences $X_1^n,\ldots,X_{K_n}^n$, we obtain the union bound
\begin{align}
    &\bbP[\widehat X^n\in B_{n,\eta}]
    \le
    \bbP[\exists j\in[1:K_n]:X_j^n\in B_{n,\eta}]
    \nonumber\\
    &\le K_n p^{\otimes n}(B_{n,\eta}).
    \label{eq:noisy_B_coverage}
\end{align}
By using Sanov's theorem \cite[Theorem~11.4.1]{CoverThomas2006}, we have
\begin{align}
    p^{\otimes n}(B_{n,\eta})
    \le
    (n+1)^{|\calX|}
    \exp(-nE_\eta)
    \label{eq:noisy_sanov}
\end{align}
where we have the exponent
\begin{align}
    E_\eta
    \triangleq
    \inf_{\substack{\rho\in\mathcal P(\mathcal X):\,\rho\ll p,\\
    d_{\TV}(\rho w,q)\le 2\eta}}
    D(\rho\|p).
\end{align} 
Since the alphabets are finite, compactness of $\mathcal P(\mathcal X)$ and lower semicontinuity of KL divergence imply that, by making $\eta$ sufficiently small, the exponent $E_\eta$ can be made arbitrarily close to $R_W(q|p)$ from below. Hence, as $R<R_W(q|p)$, we can choose $\eta>0$ small enough such that $E_\eta>R$. Combining \eqref{eq:noisy_A_bound_start}, \eqref{eq:noisy_B_coverage}, and \eqref{eq:noisy_sanov} gives
$\bbP[\widehat Z^n\in \mathcal{A}_{n,\eta}]\to0$. Finally, we also have
\begin{align}
    d_{\TV}(p_{\widehat Z^n},q^{\otimes n})\ge q^{\otimes n}(\mathcal{A}_{n,\eta})-\bbP[\widehat Z^n\in \mathcal{A}_{n,\eta}]
\end{align}
which tends to $1$ by \eqref{eq:q_typical_noisy}.
\end{proof}

\begin{remark}
The selected-sample model is related to, but not identical to, channel resolvability. Channel resolvability approximates an output distribution induced by a channel and a random codebook, and strong-converse and second-order results are known for several resolvability formulations; see, e.g., \cite{HanVerdu1993,WatanabeHayashi2014}. In Theorem~\ref{thm:noisy_converse}, the decoder is constrained to output $Z_J^n$, where $J$ is selected using the encoder-side proposal codebook without access to the channel outputs. The achievability part uses selected-sample simulation on the encoder-side input alphabet, while the converse uses input-side covering and conditional concentration through the channel.
\end{remark}

\begin{remark}
In \cite[Theorem~4.1]{Isik2024}, a weighted-sample construction in which shared samples are generated from $p_\theta$, weighted by $q_\phi/p_\theta$, and used with $K\!=\!\exp(D(q_\phi\|p_\theta)\!+\!r)$, is analyzed. Their guarantee controls the discrepancy of an expectation of a fixed measurable function, rather than total variation between the selected-sample and target distributions. The selected-sample results above give total-variation achievability and converse statements for the i.i.d. product-distribution model.
\end{remark}

%%%%%%%%%%%%%%%%%%%%%%%%%%%%%%%
\section{Conclusion}\label{sec:conclusion}
We studied selected-sample simulation, where two terminals share a finite proposal codebook generated according to a known proposal distribution, while only the encoder knows the target distribution and communicates the index of one selected proposal sample. Unlike the standard channel-synthesis and channel-resolvability formulations, our model requires the decoder output to be one of the realized proposal samples. This constraint led to a direct support/coverage converse and made the problem fundamentally different from fixed-function importance sampling, which controls the estimation of given expectations rather than total-variation approximation of a target distribution.

For finite alphabets and memoryless target and proposal distributions, we established the exact fixed-error second-order asymptotics of the logarithm of the required number of shared proposal samples. The first-order term was shown to be $nD(q\|p)$, and the second-order term was shown to be governed by the variance of the information density $\log(q(Y)/p(Y))$ under the target distribution. Achievability followed from the covering--sampling duality, specialized to the selected-sample setting, while the converse followed from a nonasymptotic support/coverage bound and its likelihood-ratio specialization. These proved the selected-sample simulation capacity, the exact second-order characterization, and a strong converse below the KL-divergence threshold.

We also introduced a two-terminal noisy selected-sample model, in which the encoder selected a noiseless proposal sequence while the decoder observed the corresponding channel output. For this model, we identified the first-order threshold as the minimum KL divergence between the proposal distribution and an input-side distribution that induces the desired target distribution through the memoryless channel. The achievability proof reduced the noisy model to selected-sample simulation on the input alphabet followed by total-variation contraction through the channel, while the converse combined input-side covering, Sanov-type bounds, and conditional concentration at the channel output. In future, we will investigate whether analogous finite-blocklength and second-order refinements can be obtained for the noisy selected-sample model.

\section*{Acknowledgment}
OpenAI ChatGPT was used to assist with language revision. The authors take responsibility for the final content. The authors have no relevant financial or nonfinancial interests to disclose.

\section*{Compliance with Ethical Standards}
This is a theoretical study for which no ethical approval was required.

\balance
	\bibliographystyle{IEEEbib}
	\bibliography{references}
	
\end{document}